\documentclass{scrartcl}
\KOMAoptions{paper=letter}

\usepackage[fixcref]{group}

\newcommand{\lrs}{\ensuremath{\mathit{LRS}}\xspace}
\newcommand{\alphahat}{\ensuremath{\widehat{\alpha}}\xspace}
\newcommand{\gammahat}{\ensuremath{\widehat{\gamma}}\xspace}
\newcommand{\alphasub}{\ensuremath{\widehat{\alpha}_{_\subseteq}}\xspace}
\newcommand{\alphasup}{\ensuremath{\widehat{\alpha}_{_\supseteq}}\xspace}
\newcommand{\gammasub}{\ensuremath{\widehat{\gamma}_{_\subseteq}}\xspace}
\newcommand{\gammasup}{\ensuremath{\widehat{\gamma}_{_\supseteq}}\xspace}
\newcommand{\diff}{\mathbin{\triangle}}

\colorlet{cola}{Set1-A}
\colorlet{colb}{Set1-B}
\colorlet{darkred}{cola!66!black}
\colorlet{darkblue}{colb!66!black}

\title{The Bipartisan Set Is the Most Discriminating Stable Tournament Solution}

\author{%
Felix Brandt\\
Technical University of Munich
}

\begin{document}

\maketitle

\begin{abstract}
Tournament solutions, which select a nonempty subset of alternatives from each tournament, are often evaluated via choice consistency conditions that relate choices from different subtournaments to each other. One such condition is stability, which demands that a set be chosen from two subtournaments if and only if it is chosen from their union.
The bipartisan set is the tournament solution that returns all alternatives that are played with positive probability in the optimal strategy of the symmetric zero-sum game given by the skew-adjacency matrix of the tournament. We prove that the bipartisan set is the only stable tournament solution that minimizes the average number of chosen alternatives at every order. Equivalently, it is the only stable tournament solution that never chooses all alternatives from a tournament of even order.
\end{abstract}

\section{Introduction}\label{sec:intro}

Consider a set of alternatives along with a choice function that determines which alternative should be selected from every two-element subset. This choice function can be represented as a tournament graph. The theory of tournament solutions explores how to choose among larger sets of alternatives based on these binary comparisons.

Formally, a tournament solution assigns to every tournament a nonempty subset of its alternatives, with the understanding that it extends the underlying choice function on pairs.
Tournament solutions are studied in social choice theory, where tournaments typically arise as majority relations, and in game theory, where tournaments correspond to symmetric zero-sum games with payoffs $-1$, $0$, and $1$ \citep[see, e.g.,][]{Lasl97a,BBH15a}. Tournament solutions are often evaluated in terms of choice consistency conditions, which relate choices from different subtournaments to each other. For example, one such condition, \alphahat (also known as set-contraction or the strong superset property), demands that the choice set be unaffected by removing unchosen alternatives. Similarly, condition \gammahat requires that a choice set selected from two subtournaments also be selected from their union.
The conjunction of both conditions is known as \emph{stability} and can be compactly written as follows: a set is chosen from two subtournaments if and only if it is chosen from their union \citep{BrHa11a}. Stability is a demanding condition, but a few attractive tournament solutions, such as the top cycle, the minimal covering set, and the bipartisan set, are stable. \citet{Bran11b} proposed an infinite hierarchy of stable tournament solutions, which contains the top cycle and the minimal covering set.

\citet{BBSS14a} showed that every stable tournament solution chooses on average at least $n/2$ alternatives from tournaments of order~$n\ge2$ and that this bound is attained at every order if and only if the tournament solution satisfies \emph{local reversal symmetry} (\lrs): an alternative is chosen if and only if it is not chosen after reversing all edges at this alternative. 
They showed that the \emph{bipartisan set} (\bp; \citealp{LLL93b}), the support of the unique optimal strategy of the symmetric zero-sum game given by a tournament's skew-adjacency matrix, attains this bound. They also characterized \bp as the unique most discriminating stable tournament solution that satisfies monotonicity, regularity, and composition-consistency. In other words, every other stable tournament solution that satisfies these properties returns more alternatives than \bp on average for some order, where the average is taken over all labeled tournaments of that order.
Whether monotonicity, regularity, and composition-consistency are required for the characterization has remained open. Regularity, which demands that all alternatives be chosen from tournaments in which all alternatives have the same degree, is particularly unsatisfactory since it lacks a normative interpretation. 
We show that none of these three axioms is needed: \bp is the unique most discriminating stable tournament solution (\Cref{thm:main}). 
\Cref{thm:main} follows from a stronger statement: \bp is the only tournament solution that satisfies \alphasup and \lrs (\Cref{thm:core}). Here, \alphasup is a weakening of \alphahat that only requires chosen alternatives to remain chosen when unchosen alternatives are removed. Moreover, the condition of being most discriminating can be replaced by the requirement of never choosing all alternatives from a tournament of even order (\Cref{rem:even}).

The proof of \Cref{thm:core} proceeds in three steps. First, we show that \alphasup and \lrs imply stability, odd choice sets, and cloning-consistency: if an alternative of a tournament is replaced by a component, the alternatives outside the component are chosen if and only if they were chosen before, and the component intersects the choice set if and only if the replaced alternative was chosen (\Cref{sec:cloning}). Second, we show that whether an alternative added to an iterated product of 3-cycles is chosen is decided by majority rule: it is chosen if and only if it dominates more than half of the product (\Cref{sec:cyclic}). Third, we deduce that, in every nonempty list of losing sets on a tournament from which all alternatives are chosen, some alternative belongs to at most half of the sets, where a set is losing if an additional alternative that dominates exactly this set is not chosen. Using the minimax theorem, we show that every disagreement with \bp yields a list that violates this property (\Cref{sec:game}). Finally, we derive \Cref{thm:main} from \Cref{thm:core} (\Cref{sec:proof-main}).
For agreement with \bp on tournaments of order at most $n$, it suffices to impose \alphasup and \lrs on tournaments of order at most $96n^{n+2}$ (\Cref{rem:finite}).

Since the bipartisan set is defined as the support of the unique Nash equilibrium of the underlying tournament game, our characterization can be viewed as an equilibrium support characterization and compared to a recent result by \citet{BrBr26b}. Their main result implies that \bp is the only tournament solution that satisfies \alphasup and a rationality condition based on probabilistic beliefs. They furthermore show that no strict refinement of \bp satisfies \alphasup.
The two characterizations of \bp trade off different assumptions. Rationality refers to the payoffs of the tournament game and to beliefs, whereas \lrs only refers to the tournament; in our approach, the tournament game appears only in the proof. Conversely, the conditions of \citeauthor{BrBr26b} only relate a game to its subgames, whereas \lrs relates tournaments that are not subtournaments of each other, and our proof uses tournaments larger than the one under consideration.

\section{Preliminaries}\label{sec:prelims}

Let $U$ be an infinite universal set of alternatives. A \emph{tournament} $T=(A,{\succ})$ consists of a finite nonempty set $A\subseteq U$ of alternatives and a connex and asymmetric \emph{dominance relation}~$\succ$ on~$A$. We write $X\succ Y$ if $x\succ y$ for all $x\in X$ and $y\in Y$. For an alternative $a\in A$, $D(a)=\{b\in A\colon a\succ b\}$ denotes the \emph{dominion} of~$a$; we write $D_{\hat T}(a)$ when referring to another tournament~$\hat T$. An alternative $a\in A$ is a \emph{Condorcet winner} if $\{a\}\succ A\setminus\{a\}$ and a \emph{Condorcet loser} if $A\setminus\{a\}\succ\{a\}$. The \emph{order} of $T$ is $|T|=|A|$, and $T|_X$ denotes the restriction of $T$ to $X\subseteq A$. We often identify a subtournament with its set of alternatives. A set is \emph{odd} or \emph{even} according to its size.

A \emph{tournament solution}~$S$ maps every tournament $T=(A,{\succ})$ to a nonempty subset $S(T)\subseteq A$, called the \emph{choice set}. We require tournament solutions to be \emph{neutral}, i.e., invariant under tournament isomorphisms, and to choose the 
dominating alternative from every tournament of order two ($S(T)=\{a\}$ whenever $T=(\{a,b\},\{(a,b)\})$).\footnote{\citet{Lasl97a} requires tournament solutions to return a Condorcet winner whenever it exists, which is stronger than our condition. \citet{BBH15a} make no such assumption.}
For a tournament $T=(A,{\succ})$ and $X\subseteq A$, we write $S(X)$ for $S(T|_X)$.

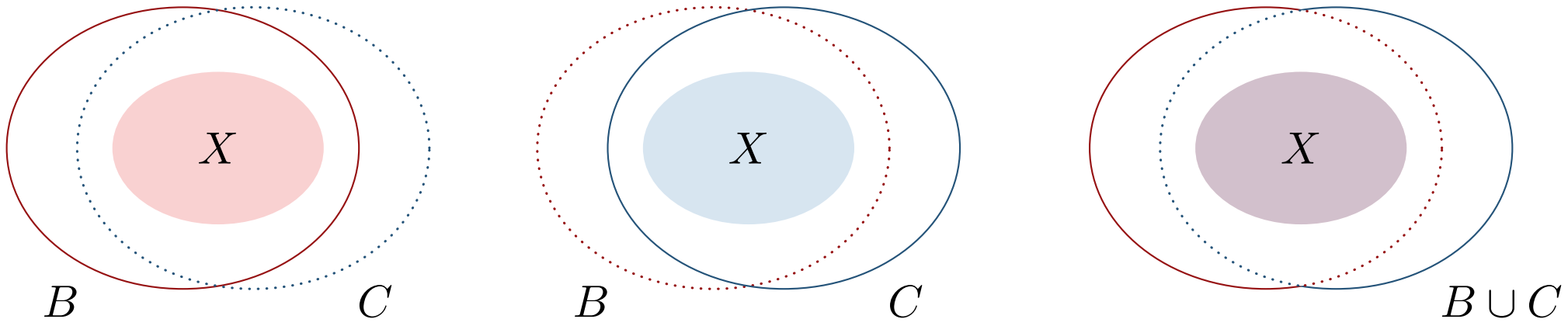
\begin{figure}[tb]
	\centering
	\tikzset{
		big/.style={x radius=1.5cm,y radius=1.2cm},
		small/.style={x radius=0.9cm,y radius=0.65cm},
		dots/.style={line width=0.6pt,line cap=round,dash pattern=on 0pt off 2pt},
		labelB/.style={shift={(-0.3,0)},anchor=north east},
		labelC/.style={shift={(0.3,0)},anchor=north west},
	}
	\begin{tikzpicture}
		\fill[cola,opacity=0.2] (0,0) ellipse[small];
		\node at (0,0) {$X$};
		\draw[darkred] (-0.3,0) ellipse[big];
		\draw[darkblue,dots] (0.3,0) ellipse[big];
		\node[labelB] at (240:1.5cm and 1.2cm) {$B$};
		\node[labelC] at (300:1.5cm and 1.2cm) {$C$};
	\end{tikzpicture}
	\qquad
	\begin{tikzpicture}
		\fill[colb,opacity=0.2] (0,0) ellipse[small];
		\node at (0,0) {$X$};
		\draw[darkred,dots] (-0.3,0) ellipse[big];
		\draw[darkblue] (0.3,0) ellipse[big];
		\node[labelB] at (240:1.5cm and 1.2cm) {$B$};
		\node[labelC] at (300:1.5cm and 1.2cm) {$C$};
	\end{tikzpicture}
	\qquad
	\begin{tikzpicture}
		\fill[cola,opacity=0.2] (0,0) ellipse[small];
		\fill[colb,opacity=0.2] (0,0) ellipse[small];
		\node at (0,0) {$X$};
		\begin{scope}[even odd rule]
			\clip (-2,-1.5) rectangle (2,1.5) (0.3,0) ellipse[big];
			\draw[darkred] (-0.3,0) ellipse[big];
		\end{scope}
		\begin{scope}[even odd rule]
			\clip (-2,-1.5) rectangle (2,1.5) (-0.3,0) ellipse[big];
			\draw[darkblue] (0.3,0) ellipse[big];
		\end{scope}
		\begin{scope}
			\clip (0.3,0) ellipse[big];
			\draw[darkred,dots] (-0.3,0) ellipse[big];
		\end{scope}
		\begin{scope}
			\clip (-0.3,0) ellipse[big];
			\draw[darkblue,dots] (0.3,0) ellipse[big];
		\end{scope}
		\node[labelC] at (300:1.5cm and 1.2cm) {$B\cup C$};
	\end{tikzpicture}
	\caption{Visualization of stability. A stable tournament solution~$S$ chooses set~$X$ from both~$B$ (left) and~$C$ (middle) if and only if it chooses the same set from~$B\cup C$ (right). The direction from the left and middle diagrams to the right diagram corresponds to \gammahat, while the converse direction corresponds to \alphahat.}
	\label{fig:stability}
\end{figure}

\begin{figure}[tb]
	\centering
	\begin{tikzpicture}[node distance=2em]
		\tikzstyle{pfeil}=[latex-latex, shorten >=1pt,draw]
		\tikzstyle{onlytext}=[]
		\node[onlytext] (SS) at (0,0) {stability};
		\node[onlytext] (ahat) [below=of SS,yshift=-1em,xshift=-6em] {$\widehat\alpha$};
		\node[onlytext] (ahat-incl) [below=of ahat,xshift=-3em] {$\widehat\alpha_{_\subseteq}$};
		\node[onlytext] (ahat-sup) [below=of ahat,xshift=3em] {$\widehat\alpha_{_\supseteq}$};
		\node[onlytext] (ghat) [below=of SS,yshift=-1em,xshift=6em] {$\widehat\gamma$};
		\node[onlytext] (ghat-incl) [below=of ghat,xshift=-3em] {$\widehat\gamma_{_\subseteq}$};
		\node[onlytext] (ghat-sup) [below=of ghat,xshift=3em] {$\widehat\gamma_{_\supseteq}$};
		\node[onlytext,node distance=2em] (ide) [below=of ahat-sup] {idempotency};
		\draw[pfeil] (SS) to[out=270,in=90] (ahat);
		\draw[pfeil] (ahat) to[out=270,in=90] (ahat-incl);
		\draw[pfeil] (ahat) to[out=270,in=90] (ahat-sup);
		\draw[pfeil] (SS) to[out=270,in=90] (ghat);
		\draw[pfeil] (ghat) to[out=270,in=90] (ghat-incl);
		\draw[pfeil] (ghat) to[out=270,in=90] (ghat-sup);
		\draw[pfeil,-latex] (ahat-sup) to[out=270,in=90] (ide);
	\end{tikzpicture}
	\caption{Logical relationships between choice consistency conditions. Stability is the conjunction of \alphahat and \gammahat, each of which is the conjunction of its two inclusions. Condition \alphasup implies idempotency.}
	\label{fig:conditions}
\end{figure}
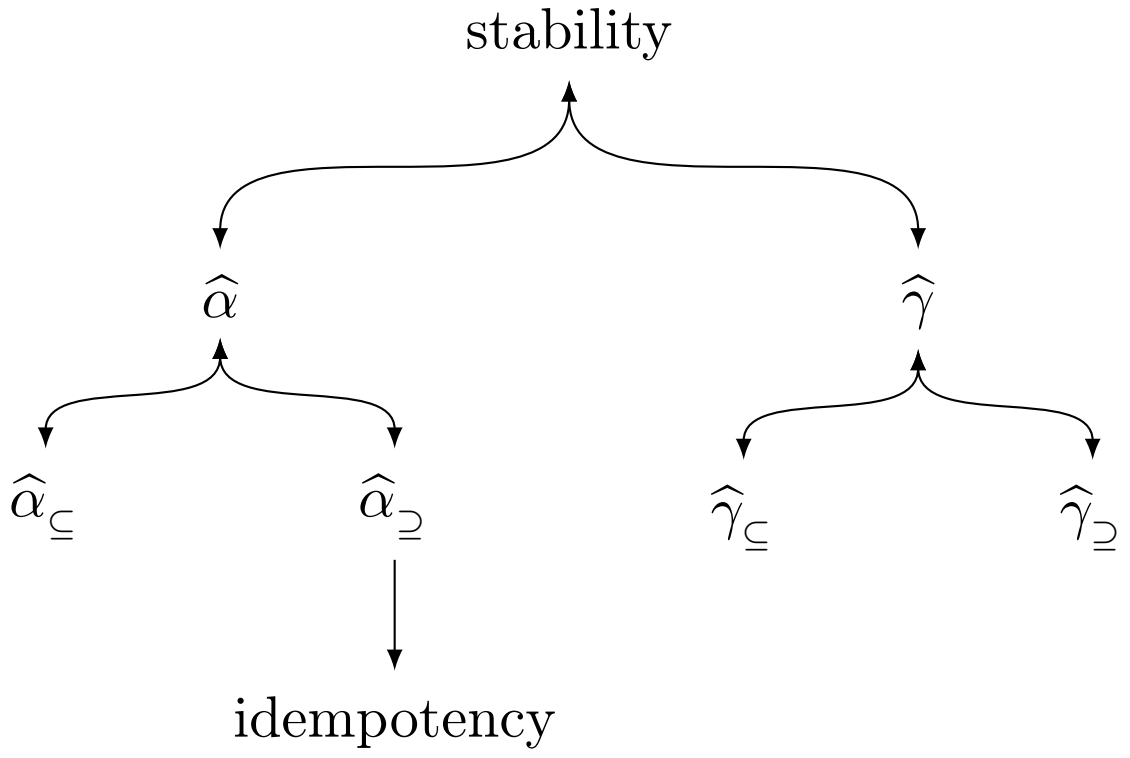

A tournament solution $S$ is \emph{stable} \citep{BrHa11a} if for all tournaments $T=(A,{\succ})$ and all nonempty sets $B,C,X\subseteq A$ with $X\subseteq B\cap C$,
\[
X=S(B)=S(C)\quad\text{if and only if}\quad X=S(B\cup C)\text.\tag{stability}
\]
\Cref{fig:stability} illustrates this condition. Condition \gammahat below corresponds to the implication from left to right, and condition \alphahat is equivalent to the implication from right to left. Hence, stability is the conjunction of
\begin{align*}
S(B)\subseteq C\subseteq B\quad&\text{implies}\quad S(C)=S(B)\text{, and}\tag{$\widehat\alpha$}\\
S(B)=S(C)\quad&\text{implies}\quad S(B\cup C)=S(B)\text.\tag{$\widehat\gamma$}
\end{align*}
Thus, unchosen alternatives can be removed, and sets with the same choice set can be merged. Following \citet[Remark~1]{BrHa11a}, we split each of these conditions into two inclusions. Conditions \alphasub and \alphasup result from \alphahat by weakening $S(C)=S(B)$ in the consequence to $S(C)\subseteq S(B)$ and $S(C)\supseteq S(B)$, respectively. Similarly, \gammasub and \gammasup result from \gammahat by weakening $S(B\cup C)=S(B)$ to $S(B)\subseteq S(B\cup C)$ and $S(B)\supseteq S(B\cup C)$, respectively. In particular, \alphasup requires that chosen alternatives remain chosen when unchosen alternatives are removed. It implies \emph{idempotency}, i.e., $S(S(T))=S(T)$ for every tournament~$T$, since $S(T)\subseteq S(S(T))\subseteq S(T)$. \Cref{fig:conditions} summarizes these relationships.

Given a tournament $T=(A,{\succ})$, a set $X\subseteq A$ is \emph{$S$-stable} if $S(X)=X$ and $a\notin S(X\cup\{a\})$ for all $a\in A\setminus X$. If $S$ is stable, then every $S$-stable set equals $S(T)$ by \alphahat and \gammahat; in particular, two $S$-stable sets in the same tournament cannot be disjoint.

Let $\mu_n(S)$ be the average size of $S(T)$ over all labeled tournaments $T$ of order~$n$. Following \citet{BBSS14a}, a tournament solution is \emph{most discriminating} within a class of tournament solutions if no other member of the class chooses fewer alternatives on average at some order.

The \emph{skew-adjacency matrix} $G(T)=(g_{ab})_{a,b\in A}$ of $T$ is given by $g_{ab}=1$ if $a\succ b$, $g_{ab}=-1$ if $b\succ a$, and $g_{aa}=0$. It defines a symmetric zero-sum game. The \emph{bipartisan set} \citep{LLL93b} is $\bp(T)=\{a\in A\colon p_T(a)>0\}$, where $\Delta(A)$ denotes the set of probability distributions on $A$ and $p_T\in\Delta(A)$ is the unique probability distribution with $G(T)p_T\le0$, i.e., the unique optimal mixed strategy of this game. Uniqueness follows from the fact that every principal submatrix of $G(T)$ of even order is invertible \citep{LLL93b,FiRy95a}.

For $X\subseteq A$, let $T^X$ be the tournament obtained from $T$ by reversing the dominance relation between $X$ and $A\setminus X$. In particular, $T^a=T^{\{a\}}$ is the tournament that is \emph{locally reversed} at~$a$. A tournament solution $S$ satisfies \emph{local reversal symmetry} (\lrs) if for all tournaments $T=(A,{\succ})$ of order at least two and all $a\in A$,
\[
a\in S(T)\quad\text{if and only if}\quad a\notin S(T^a)\text.\tag{\lrs}
\]

The optimal strategy remains optimal when unchosen alternatives are removed. If two sets of alternatives have the same bipartisan set, their optimal strategies coincide by uniqueness and remain optimal on the union. Thus, \bp is stable \citep{LLL93b,BrHa11a}. \citet[][Theorem~7]{BBSS14a} have shown that \bp satisfies \lrs. To see this, let $a\in A$ and $p=p_{T|_{A\setminus\{a\}}}$. Then $(Gp)_a\ne0$, since otherwise $p$ would be a nonzero kernel vector on the support of $p$ together with $a$, which is even. Hence, $a\notin\bp(T)$ if and only if $(Gp)_a<0$. Local reversal at $a$ negates $(Gp)_a$, so \bp satisfies \lrs. 
Since \bp is stable and satisfies \lrs, it attains the lower bound $n/2$ of \citeauthor{BBSS14a} at every order~$n\ge2$.

\section{Results}\label{sec:results}

Our main result shows that no stable tournament solution selects fewer alternatives on average than \bp.

\begin{theorem}\label{thm:main}
The bipartisan set is the most discriminating stable tournament solution.
\end{theorem}

Our proof proceeds through the following stronger formulation.

\begin{theorem}\label{thm:core}
The bipartisan set is the only tournament solution satisfying \alphasup and \lrs.
\end{theorem}

We add four remarks.

\begin{remark}\label{rem:order-two}
Fixing choices from tournaments of order two is needed in \Cref{thm:main,thm:core} only to rule out the tournament solution $\overline{\bp}\colon T\mapsto\bp(\overline T)$, where $\overline T$ results from $T$ by reversing the dominance relation. 
Without this requirement, \bp and $\overline{\bp}$ are the only tournament solutions satisfying \alphasup and \lrs, as well as the only most discriminating stable tournament solutions. 
\end{remark}

\begin{remark}\label{rem:alpha}
Stability cannot be weakened to \alphahat in \Cref{thm:main}. A computer search yields a tournament solution $S$ satisfying \alphahat with $\mu_7(S)=57029/16384<7/2=\mu_7(\bp)$.
\end{remark}

\begin{remark}\label{rem:even}
A stable tournament solution satisfies \lrs if and only if it never chooses all alternatives from a tournament of even order. Hence, by \Cref{thm:core}, \bp is the only stable tournament solution with this property. We prove this equivalence in \Cref{sec:proof-main}.
\end{remark}

\begin{remark}\label{rem:finite}
For $n\ge1$, let $N(n)$ be the least $N\ge n$ such that every tournament solution satisfying \alphasup and \lrs on all tournaments of order at most $N$ agrees with \bp on all tournaments of order at most $n$. We prove in \Cref{sec:proof-core} that
\[
 N(n)\le 96n^{n+2}.
\]
Computer searches give sharper bounds for small $n$.\footnote{For $n=6$ and $n=7$, we have $N(n)=7$: on tournaments of order at most~$6$, some stable tournament solutions satisfying \lrs differ from \bp on tournaments of order~$6$, whereas on tournaments of order at most~$7$, \bp is the only one. For $n=8$ and $n=9$, we have $N(n)\ge10$, since a tournament solution found by \citet{Kief24a} differs from \bp on tournaments of order~$8$ and satisfies stability and \lrs on all tournaments of order at most~$9$. For $n=10$, we have $N(10)\ge14$.}
\end{remark}

\Cref{thm:main} can be read as an escape from Arrow's impossibility theorem \citep{Arro51a}. By a theorem of \citet{McGa53a}, every tournament is the majority relation of a profile of linear preferences of an odd number of voters. Tournament solutions can therefore be viewed as social choice functions that only depend on the pairwise majority relation. Such social choice functions are anonymous and neutral, and they satisfy Arrow's independence of irrelevant alternatives, since the choice from a feasible set only depends on the voters' preferences over this set. Moreover, \bp is Pareto-optimal, because it is contained in the uncovered set \citep{LLL93b} and an alternative that is Pareto-dominated is covered by every alternative that Pareto-dominates it. By Arrow's theorem, such a social choice function cannot be rationalized by a weak order or, equivalently, satisfy Arrow's choice axiom \citep{Arro59a}. Stability is a weakening of Arrow's choice axiom, and every stable choice function can still be rationalized by a preference relation over sets of alternatives \citep{BrHa11a}. \Cref{thm:main} shows that, once rationalizability is weakened to stability, \bp is the most discriminating possibility.

\section{Proof of \texorpdfstring{\Cref{thm:core}}{Theorem 2}}\label{sec:proof-core}

The proof of \Cref{thm:core} proceeds in three steps, one per subsection.

\subsection{Stability, Odd Choice Sets, and Cloning-Consistency}\label{sec:cloning}

We show that \alphasup and \lrs already imply stability (\Cref{lem:stability}). To this end, we first establish some properties of stable tournament solutions that satisfy \lrs (\Cref{lem:switching}).

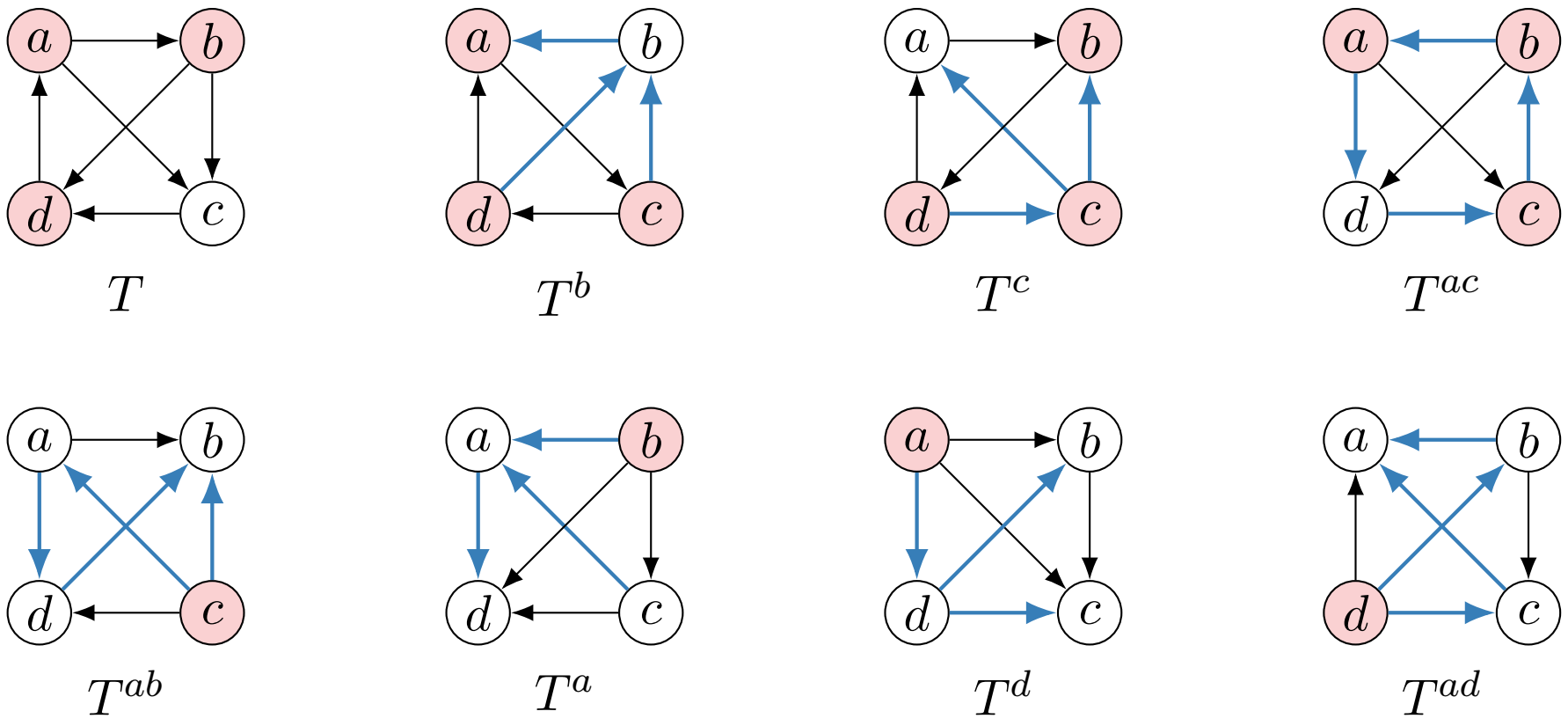
\begin{figure}[tb]
	\centering
	\begin{tikzpicture}[>=Latex]
		\tikzstyle{vertex}=[minimum height={height("$d$")+6pt},inner sep=0,circle,draw]
		\tikzstyle{rev}=[colb,thick]
		\foreach \x/\y/\l/\fa/\fb/\fc/\fd/\sa/\sb/\sc/\sd in {
			0/0/T/cola!20/cola!20/white/cola!20/0/0/0/0,
			3.3/0/T^b/cola!20/white/cola!20/cola!20/0/1/0/0,
			6.6/0/T^c/white/cola!20/cola!20/cola!20/0/0/1/0,
			9.9/0/T^{ac}/cola!20/cola!20/cola!20/white/1/0/1/0,
			0/-3/T^{ab}/white/white/cola!20/white/1/1/0/0,
			3.3/-3/T^a/white/cola!20/white/white/1/0/0/0,
			6.6/-3/T^d/cola!20/white/white/white/0/0/0/1,
			9.9/-3/T^{ad}/white/white/white/cola!20/1/0/0/1}{
			\begin{scope}[xshift=\x cm,yshift=\y cm]
				\node[vertex,fill=\fa] (a) at (0,1.3) {$a$};
				\node[vertex,fill=\fb] (b) at (1.3,1.3) {$b$};
				\node[vertex,fill=\fc] (c) at (1.3,0) {$c$};
				\node[vertex,fill=\fd] (d) at (0,0) {$d$};
				\node at (0.65,-0.6) {$\l$};
			\end{scope}
			\foreach \u/\v/\su/\sv in {a/b/\sa/\sb, b/c/\sb/\sc, c/d/\sc/\sd, d/a/\sd/\sa, a/c/\sa/\sc, b/d/\sb/\sd}{
				\ifnum\su=\sv \draw[->] (\u)--(\v); \else \draw[->,rev] (\v)--(\u); \fi
			}
		}
	\end{tikzpicture}
	\caption{The eight switches of an example tournament $T$. Shaded alternatives are chosen by \bp, and blue edges are reversed relative to~$T$. The switches in the top row are isomorphic to $T$, and those in the bottom row are transitive. Each odd subset of $\{a,b,c,d\}$ is chosen by exactly one switch, and no even subset is chosen by any switch (\Cref{lem:switching}). Moreover, each alternative $x$ is chosen from exactly one of $T$ and $T^x$ (\lrs).}
	\label{fig:switches}
\end{figure}

For a tournament $T=(A,{\succ})$, the tournaments $T^Y$ with $Y\subseteq A$ are the \emph{switches} of $T$ (see \Cref{fig:switches}); equivalently, $T^Y$ results from $T$ by local reversals at all alternatives in $Y$. Since $T^Y=T^{A\setminus Y}$ and $(T^Y)^Z=T^{Y\diff Z}$, a switch determines $Y$ only up to complementation, and $T$ has $2^{|A|-1}$ switches. If $\hat T=(\hat A,\hat\succ)$ is a tournament with $A\subseteq\hat A$ and $\hat T|_A=T$, the switch $\hat T^{\hat Y}$ \emph{extends} $T^Y$ if $\hat Y\cap A=Y$. The key observation is that if $S(T^Y)=X$, then exactly one extension of $T^Y$ chooses $X$. Indeed, by \alphahat, an extension $\hat T^{\hat Y}$ chooses $X$ only if no $b\in\hat A\setminus A$ is chosen from $X\cup\{b\}$ in $\hat T^{\hat Y}$. Adding $b$ to $\hat Y$ or removing it amounts to a local reversal at $b$, so by \lrs this holds for exactly one of the two options for each $b$. Conversely, if it holds for every $b$, then \gammahat merges $A$ and the sets $X\cup\{b\}$ into $\hat A$ with choice set $X$.

\begin{lemma}[Switching]\label{lem:switching}
Let $S$ be a stable tournament solution satisfying \lrs. Further, let $T=(A,{\succ})$ be a tournament, $\emptyset\ne B\subseteq A$, $C=A\setminus B$, and $Y_0\subseteq B$. As $Y$ ranges over the subsets of $A$ with $Y\cap B=Y_0$, the map $Y\mapsto S(T^Y)\cap C$ is a bijection onto the subsets of $C$. Consequently, every odd subset of $A$ is chosen by exactly one switch of $T$, and no even subset is chosen by any switch.
\end{lemma}
\begin{proof}
We show the statement by induction on $|C|$; the case $C=\emptyset$ is trivial. Let $J\subsetneq C$. By induction applied to $T|_{B\cup J}$, exactly one switch $(T|_{B\cup J})^Y$ with $Y\cap B=Y_0$ chooses a set $X\supseteq J$. By the observation above, exactly one of its extensions to $A$ chooses $X$, and $X\cap C=J$. Conversely, if a switch $T^{Y'}$ with $Y'\cap B=Y_0$ chooses a set $X'$ with $X'\cap C=J$, then $X'\subseteq B\cup J$, so its restriction to $B\cup J$ chooses $X'$ by \alphahat. Hence, this restriction is the switch found above, $X'=X$, and $T^{Y'}$ is the extension found above. Thus, each proper subset of $C$ is attained for exactly one of the $2^{|C|}$ sets $Y$, and the remaining set attains $C$.

For the second statement, let $a\in A$ and take $B=\{a\}$ and $Y_0=\emptyset$. Then, for every $X\subseteq A\setminus\{a\}$, the number of switches choosing $X$ plus the number of switches choosing $X\cup\{a\}$ equals one. Since no switch chooses $\emptyset$, induction on $|X|$ shows that every odd set is chosen by exactly one switch and every even set by none.
\end{proof}

Applying \Cref{lem:switching} to smaller tournaments, we can now weaken stability to \alphasup.

\begin{lemma}\label{lem:stability}
Every tournament solution satisfying \alphasup and \lrs is stable.
\end{lemma}
\begin{proof}
We show by induction on~$n$ that \alphahat and \gammahat hold for all tournaments $T=(A,{\succ})$ of order at most~$n$, where we may assume that $B=A$ in \alphahat and $B\cup C=A$ in \gammahat. This is trivial for $n=1$. Let $n\ge2$ and assume that \alphahat and \gammahat hold for all tournaments of order less than~$n$. Since the results above also hold for tournament solutions that are only defined on tournaments up to a fixed order, they apply to all tournaments of order less than~$n$. In particular, the choice sets of these tournaments are odd by \Cref{lem:switching}, and every $S$-stable set in such a tournament equals its choice set.

We first show \alphahat for a tournament $T=(A,{\succ})$ of order~$n$. We may assume that $X=S(T)\ne A$. By \alphasup, $X\subseteq S(X)$, so $S(X)=X$ and $X$ is odd. Let $a\in A\setminus X$. By \alphasup, $X\subseteq S(X\cup\{a\})$. If $X\cup\{a\}\ne A$, then $S(X\cup\{a\})$ is odd, and since $X\cup\{a\}$ is even, $S(X\cup\{a\})=X$. If $X\cup\{a\}=A$, then $S(X\cup\{a\})=X$ by definition. Hence, $X$ is $S$-stable in $T$, and thus in $T|_C$ for every $C$ with $X\subseteq C\subsetneq A$. Since $C$ has order less than~$n$, $S(C)=X$. Thus, \alphahat holds for~$T$.

It remains to show \gammahat for tournaments of order~$n$. Let $T=(A,{\succ})$ be a tournament of order at least two and at most~$n$, let $a\in A$, and let $X=S(A\setminus\{a\})$. We first show that
\[
a\in S(T)\quad\text{if and only if}\quad a\in S(X\cup\{a\}).
\]
If $a\notin S(T)$, then \alphahat gives first $S(T)=X$ and then $S(X\cup\{a\})=X$. Applying the same argument to $T^a$ gives the converse by \lrs, since local reversal at $a$ leaves $T|_{A\setminus\{a\}}$ unchanged and commutes with restriction to $X\cup\{a\}$.

Now let $T=(A,{\succ})$ have order~$n$, and let $A=B\cup C$ with $S(B)=S(C)=X$. By \alphahat, $S(X\cup\{a\})=X$ for every $a\in C\setminus B$. Starting with $B$, add the alternatives of $C\setminus B$ one at a time. As long as the choice set is $X$, the equivalence above, applied to the current set together with the next alternative $a$, shows that $a$ is unchosen, since $a\notin S(X\cup\{a\})$. Hence, by \alphahat, the choice set remains $X$. Thus, $S(A)=X$.
\end{proof}

From now on, we assume that $S$ satisfies \alphasup and \lrs, and hence, by \Cref{lem:stability}, is stable.

\Cref{lem:switching} implies the following splitting property, which we use repeatedly.

\begin{corollary}[Splitting]\label{cor:splitting}
Let $T=(A,{\succ})$ be a tournament and $Y\subseteq A$. If $S(T)\ne S(T^Y)$, then both $Y$ and $A\setminus Y$ intersect $S(T)\diff S(T^Y)$.
\end{corollary}
\begin{proof}
Let $B=S(T)\diff S(T^Y)$, which is nonempty, and suppose that $Y\cap B=\emptyset$; the case $(A\setminus Y)\cap B=\emptyset$ is symmetric. Then $Y$ and $\emptyset$ have the same intersection with $B$, and $S(T^Y)$ and $S(T^\emptyset)=S(T)$ have the same intersection with $A\setminus B$. By \Cref{lem:switching}, $Y=\emptyset$, contradicting $S(T)\ne S(T^Y)$.
\end{proof}

A \emph{component} of a tournament $T=(A,{\succ})$ is a nonempty set $B\subseteq A$ such that $B\succ\{a\}$ or $\{a\}\succ B$ for every $a\in A\setminus B$. Let $\tilde T=(\tilde A,\tilde\succ)$ be a tournament and, for every $c\in\tilde A$, let $T_c=(B_c,\succ_c)$ be a tournament, where the sets $B_c$ are pairwise disjoint. The \emph{product} $\prod(\tilde T,(T_c)_{c\in\tilde A})$ is the tournament $T=(A,{\succ})$ with $A=\bigcup_{c\in\tilde A}B_c$ such that for all $b\in B_c$ and $b'\in B_{c'}$,
\[
b\succ b'\quad\text{if and only if}\quad\text{$c=c'$ and $b\succ_c b'$, or $c\ne c'$ and $c\mathrel{\tilde\succ}c'$.}
\]
The sets $B_c$ are components of $T$, and $\tilde T$ is called the \emph{summary} of~$T$. Let $\pi\colon A\to\tilde A$ map every alternative in $B_c$ to $c$. A tournament solution $S$ is \emph{cloning-consistent} if for every product $T=\prod(\tilde T,(T_c)_{c\in\tilde A})$,
\[
\pi(S(T))=S(\tilde T)\text.
\]
In other words, a component of a product intersects the choice set if and only if the corresponding alternative of the summary is chosen. Cloning-consistency adapts the independence of clones condition of \citet{Tide87a} to tournament solutions, with components in the role of sets of clones. It is a weakening of composition-consistency \citep{LLL96a}; see also \citet{Bran13a}.

\begin{lemma}\label{lem:cloning}
Every tournament solution satisfying \alphasup and \lrs is cloning-consistent.
\end{lemma}
\begin{proof}
By replacing the components by single alternatives one at a time, it suffices to consider the case in which all components except one are singletons. Hence, we may assume that $\tilde A=C\cup\{c\}$ and $A=C\cup B$, where $B$ is a component of $T$ that replaces $c$, $T|_C=\tilde T|_C$, and $\pi$ maps $B$ to $c$ and fixes $C$.

For $Y\subseteq C$, define
\[
 F(Y)=S(T^Y)\cap C\qquad\text{and}\qquad
 \widetilde F(Y)=S(\tilde T^Y)\cap C.
\]
By \Cref{lem:switching}, both maps are bijections from the subsets of $C$ to the subsets of $C$. We show that their inverses agree, first on odd sets and then on even sets.

Let $K\subseteq C$ be odd and $Y=\widetilde F^{-1}(K)$. Since $S(\tilde T^Y)$ is odd by \Cref{lem:switching}, it equals $K$. For every $b\in B$, the restriction of $T^Y$ to $C\cup\{b\}$ is a copy of $\tilde T^Y$ with $b$ in place of $c$, so it also chooses $K$. By \gammahat, $S(T^Y)=K$, and hence $F^{-1}(K)=Y$.

Now let $J\subseteq C$ be even. For each $a\in C$, put $K=J\diff\{a\}$. We claim that
\[
 a\in F^{-1}(J)\diff F^{-1}(K).
\]
Indeed, the two switches indexed by $F^{-1}(J)$ and $F^{-1}(K)$ have choice sets that differ within $C$ only at $a$. By \Cref{cor:splitting}, the set of alternatives switched to pass from one tournament to the other must intersect the symmetric difference of their choice sets. Since this switching set is contained in $C$, it must contain $a$. The same argument applies to $\widetilde F$. As the inverses agree on the odd set $K$, they agree on whether $a$ belongs to the inverse image of $J$. This holds for every $a\in C$, so $F^{-1}(J)=\widetilde F^{-1}(J)$.

In particular, $F(\emptyset)=\widetilde F(\emptyset)$, so the two choice sets agree on $C$. If $c\notin S(\tilde T)$, the argument for odd sets with $Y=\emptyset$ gives $S(T)=S(\tilde T)$. Conversely, if $S(T)\cap B=\emptyset$, then \alphahat gives $S(T|_{C\cup\{b\}})=S(T)$ for any $b\in B$, so $c\notin S(\tilde T)$. Thus, $\pi(S(T))=S(\tilde T)$.
\end{proof}

Cloning-consistency leaves open which alternatives of a component are chosen. A tournament is \emph{vertex-transitive} if, for any two of its alternatives, some automorphism maps one to the other. If a component is vertex-transitive, neutrality implies that it is either contained in the choice set or disjoint from it, since every automorphism of a component extends to an automorphism of the whole tournament.

\subsection{Dominating the Majority of an Iterated Product of 3-Cycles}\label{sec:cyclic}

A tournament $T=(A,{\succ})$ is \emph{$S$-positive} if $S(T)=A$. For $S=\bp$, these are the positive tournaments of \citet{FiRy95a}. Let $T$ be $S$-positive, $B\subseteq A$, and $x\in U\setminus A$, and let $\hat T$ be the tournament on $A\cup\{x\}$ with $\hat T|_A=T$ and $D_{\hat T}(x)=B$. We say that $B$ \emph{wins} and write $f_T(B)=1$ if $x\in S(\hat T)$. Otherwise, $B$ \emph{loses}, we write $f_T(B)=0$, and $S(\hat T)=A$ by \alphahat. By neutrality, $f_T(B)$ does not depend on $x$. We call $f_T$ the \emph{criterion} of $T$ and say that it is \emph{majority} if $f_T(B)=1$ exactly when $|B|>|A|/2$. By \lrs, $f_T$ is \emph{self-dual}, i.e., $f_T(A\setminus B)=1-f_T(B)$. Moreover, $f_T(A)=1$ and hence $f_T(\emptyset)=0$, since an alternative $x$ with $\{x\}\succ A$ is the only alternative chosen from $\{x,a\}$ for every $a\in A$, and thus from $A\cup\{x\}$ by \gammahat. Let $C_3$ denote the 3-cycle. Since $C_3$ is vertex-transitive, it is $S$-positive by neutrality, and $f_{C_3}$ is invariant under rotations.

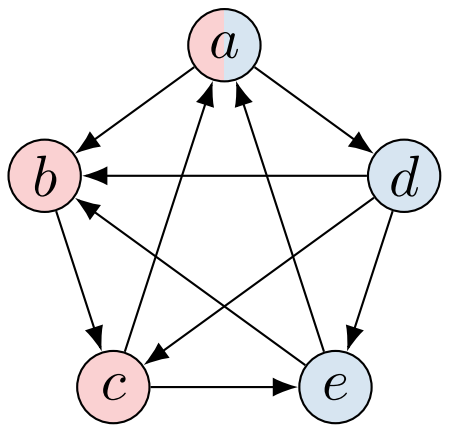
\begin{figure}[tb]
	\centering
	\begin{tikzpicture}[>=Latex]
		\tikzstyle{vertex}=[minimum height={height("$d$")+6pt},inner sep=0,circle,draw]
		\tikzstyle{halfvertex}=[vertex,path picture={\fill[cola!20] (path picture bounding box.north west) rectangle (path picture bounding box.south); \fill[colb!20] (path picture bounding box.north east) rectangle (path picture bounding box.south);}]
		\draw
		(90:1.25) node[halfvertex] (a) {$a$}
		(162:1.25) node[vertex,fill=cola!20] (b) {$b$}
		(234:1.25) node[vertex,fill=cola!20] (c) {$c$}
		(18:1.25) node[vertex,fill=colb!20] (d) {$d$}
		(306:1.25) node[vertex,fill=colb!20] (e) {$e$};
		\draw[->] (a)--(b);
		\draw[->] (b)--(c);
		\draw[->] (c)--(a);
		\draw[->] (a)--(d);
		\draw[->] (d)--(e);
		\draw[->] (e)--(a);
		\draw[->] (c)--(e);
		\draw[->] (d)--(b);
		\draw[->] (d)--(c);
		\draw[->] (e)--(b);
	\end{tikzpicture}
	\caption{The tournament in the proof of \Cref{lem:singletons}. The 3-cycles $\{a,b,c\}$ and $\{a,d,e\}$ share alternative~$a$.}
	\label{fig:singletons}
\end{figure}

\begin{lemma}\label{lem:singletons}
The criterion of $C_3$ is majority.
\end{lemma}
\begin{proof}
By rotation invariance, either all singletons of $C_3$ win or all lose. Suppose that singletons win on $C_3$, so that two-element sets lose by self-duality. Consider the tournament on $\{a,b,c,d,e\}$ in \Cref{fig:singletons}.
The dominions of $b$ and $c$ in $\{a,d,e\}$ are $\emptyset$ and $\{a,e\}$, and those of $d$ and $e$ in $\{a,b,c\}$ are $\{b,c\}$ and $\{a,b\}$. All of them lose, so \gammahat implies that $S(\{a,b,c,d,e\})$ equals both $\{a,b,c\}$ and $\{a,d,e\}$, a contradiction. Hence, singletons lose on $C_3$, two-element sets win, and $f_{C_3}$ is majority.
\end{proof}

To extend majority from $C_3$ to larger tournaments, we compare the criteria of two $S$-positive tournaments. Given a list $(B_{a'})_{a'\in A'}$ of subsets of a set $A$, we view the indicator vectors of the sets $B_{a'}$ as the \emph{columns} of a matrix and identify the \emph{row} of $a\in A$ with the set $\{a'\in A'\colon a\in B_{a'}\}$.

\begin{lemma}\label{lem:lists}
Let $T=(A,{\succ})$ and $T'=(A',{\succ'})$ be $S$-positive tournaments with $A\cap A'=\emptyset$, and let $(B_{a'})_{a'\in A'}$ be a list of subsets of $A$. If all columns lose on $T$, then some row loses on $T'$.
\end{lemma}
\begin{proof}
Consider the tournament on $A\cup A'$ whose restrictions to $A$ and $A'$ are $T$ and $T'$ and in which each $a'\in A'$ dominates exactly $B_{a'}$ in $A$. Then the dominion of each $a\in A$ in $A'$ is the complement of its row. If all rows win on $T'$, then every alternative of $A$ has a losing dominion in $A'$ by self-duality, and every alternative of $A'$ has a losing dominion in $A$. Hence, $A$ and $A'$ are disjoint $S$-stable sets, a contradiction.
\end{proof}

\begin{figure}[tb]
	\centering
	\begin{tikzpicture}[>=Latex]
		\tikzstyle{component}=[circle,fill=gray!20,minimum size=1.8cm]
		\tikzstyle{dot}=[circle,fill,inner sep=0,minimum size=3.5pt]
		\tikzstyle{small}=[->,>={Latex[length=3pt,width=2.5pt]},shorten >=0.5pt,shorten <=0.5pt]
		\foreach \u/\ang in {0/90,1/330,2/210}{
			\node[component] (B\u) at (\ang:2) {};
			\begin{scope}[shift={(\ang:2)}]
				\foreach \v/\angv in {0/90,1/330,2/210}{\node[dot] (\u\v) at (\angv:0.55) {};}
			\end{scope}
			\draw[small] (\u0)--(\u1);
			\draw[small] (\u1)--(\u2);
			\draw[small] (\u2)--(\u0);
		}
		\draw[->] (B0)--(B1);
		\draw[->] (B1)--(B2);
		\draw[->] (B2)--(B0);
	\end{tikzpicture}
	\caption{The tournament $P_2$, which results from $C_3$ by replacing every alternative with a copy of $C_3$. Components are shaded, and an arrow from or to a component refers to all of its alternatives.}
	\label{fig:product}
\end{figure}
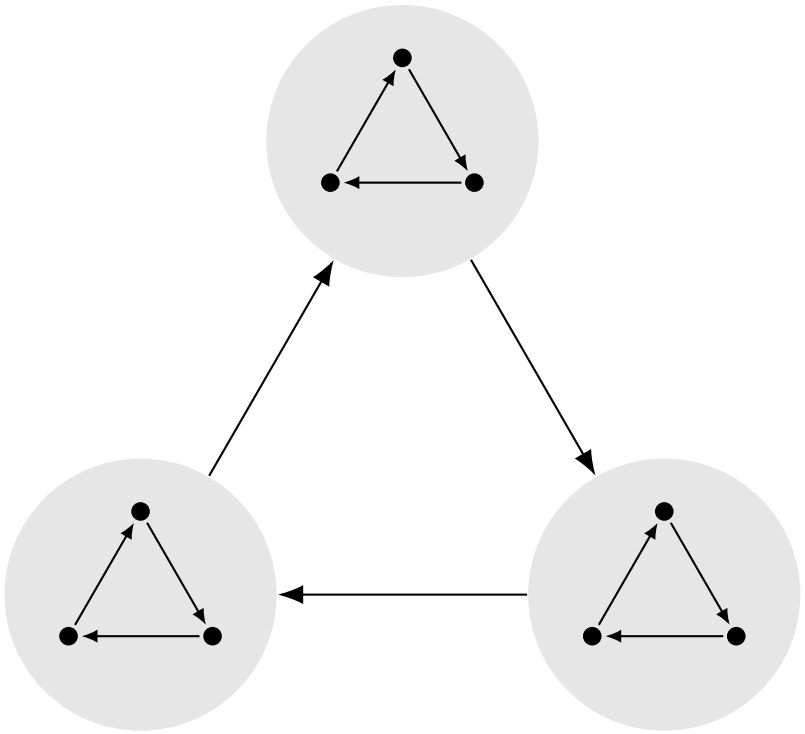

We apply \Cref{lem:lists} to iterated products of 3-cycles. Let $P_1=C_3$, and for $d\ge1$, let $P_{d+1}$ be the product of $P_d$ with copies of $C_3$, i.e., the tournament obtained from $P_d$ by replacing every alternative with a copy of $C_3$ (see \Cref{fig:product}). We identify the alternatives of $P_d$ with the vectors in $\mathbb F_3^d$, where $\mathbb F_3$ is the field with three elements, such that $x\succ y$ if and only if the first nonzero coordinate of $y-x$ is $1$. In particular, the last coordinate indexes the alternatives within the copies of $C_3$ introduced last. Every translation of $\mathbb F_3^d$ is an automorphism of $P_d$, so $P_d$ is vertex-transitive and hence $S$-positive by neutrality.

\begin{lemma}\label{lem:cardinality}
For every $d\ge1$, $f_{P_d}(B)$ only depends on $|B|$.
\end{lemma}
\begin{proof}
We first show that $f_{P_d}(B)=f_{P_d}(\varphi(B))$ for every $B\subseteq\mathbb F_3^d$ and every invertible linear map $\varphi\colon\mathbb F_3^d\to\mathbb F_3^d$. Although $\varphi$ need not be an automorphism of $P_d$, the following list has translates of $\varphi(B)$ as rows. Suppose that $B$ loses, and consider the sets $B_b=B-\varphi^{-1}(b)$ indexed by the alternatives $b$ of a disjoint copy of $P_d$. Each $B_b$ is a translate of $B$ and thus loses, since translations are automorphisms of $P_d$. The row of $a\in\mathbb F_3^d$ is
\[
 \{b\in\mathbb F_3^d\colon a\in B_b\}=\varphi(B)-\varphi(a).
\]
By \Cref{lem:lists}, some row loses, and hence so does its translate $\varphi(B)$. Applying this argument to $\varphi^{-1}$ gives the converse.

Now let $x\in B$ and $y\in\mathbb F_3^d\setminus B$, and let $B'=(B\setminus\{x\})\cup\{y\}$. Choose an invertible linear map $\varphi$ that maps $y-x$ to the last unit vector. Then $\varphi(x)$ and $\varphi(y)$ belong to the same copy of $C_3$ introduced last, and $\varphi(B)$ and $\varphi(B')$ agree outside this copy and contain equally many of its alternatives. Hence, a rotation of this copy maps $\varphi(B)$ to $\varphi(B')$. Since this rotation is an automorphism of $P_d$, the sets $\varphi(B)$ and $\varphi(B')$ have the same criterion value, and thus so do $B$ and $B'$ by the first part. The lemma follows since any two sets of the same size are connected by a sequence of such exchanges.
\end{proof}

\begin{lemma}\label{lem:majority}
For every $d\ge1$, the criterion of $P_d$ is majority.
\end{lemma}
\begin{proof}
Let $r=3^d$. By \Cref{lem:cardinality}, we may say that a size $k$ wins or loses. We first show that every size $k\ge 2r/3$ wins. Otherwise, there are three losing sets of size $k$ with pairwise disjoint complements. Indexing them by the alternatives of a disjoint copy of $C_3$, every alternative of $P_d$ belongs to at least two of them, so all rows win on $C_3$ by \Cref{lem:singletons}, contradicting \Cref{lem:lists}. By self-duality, every size at most $r/3$ loses.

Now suppose that some size $k$ with $r/2<k<2r/3$ loses, so that the size $r-k$ wins by self-duality. We construct $r$ losing sets such that every alternative belongs to exactly $r-k$ of them. Indexing these sets by the alternatives of a disjoint copy of $P_d$, every row has size $r-k$ and wins, contradicting \Cref{lem:lists}. To construct these sets, write $r(r-k)=uk+t$ with $0\le t<k$. Then
\[
 r-u\ge \frac{r(2k-r)}{k}>1,
\]
since $2k-r\ge1$ and $k<r$. Hence, we can take $u$ sets of size $k$, two sets whose sizes are at most $r/3$ and sum to $t$, which is possible since $t<2r/3$, and $r-u-2$ empty sets. All of these sizes lose. To realize them, write down the alternatives of $P_d$ in some fixed order, repeat this sequence $r-k$ times, and cut the result into consecutive segments of the prescribed sizes. Each segment consists of distinct alternatives since its length is at most $r$, and every alternative appears in exactly $r-k$ segments. Hence, every strict majority wins, and the criterion is majority by self-duality.
\end{proof}

\subsection{Dominating the Weighted Majority of a Positive Tournament}\label{sec:game}

Using \Cref{lem:majority}, we now compare an arbitrary $S$-positive tournament with a sufficiently large iterated product of 3-cycles.

\begin{lemma}\label{lem:losing-list}
Let $T=(A,{\succ})$ be an $S$-positive tournament. In every nonempty list of losing sets on $T$, some alternative belongs to at most half of the sets.
\end{lemma}
\begin{proof}
Suppose that every alternative belongs to more than half of the sets in a list of $m\ge1$ losing sets, and hence to at least $(m+1)/2$ of them. Let $r=3^d$ be the smallest power of three greater than $m^2$, and write $r=qm+s$ with $0\le s<m$. Since $m$ need not be a power of three, we take $q$ copies of the list and append $s$ empty sets. Since $q\ge m>s$, every alternative belongs to at least
\[
 q\,\frac{m+1}{2}=\frac{r+q-s}{2}>\frac r2
\]
of the $r$ resulting sets. Indexing these sets by the alternatives of a disjoint copy of $P_d$, every row wins by \Cref{lem:majority}, whereas every column loses. This contradicts \Cref{lem:lists}.
\end{proof}

By the minimax theorem, \Cref{lem:losing-list} is equivalent to the existence, for every $S$-positive tournament $T=(A,{\succ})$, of weights $w\in\Delta(A)$ such that every set of weight more than $1/2$ wins. We do not need these weights and use \Cref{lem:losing-list} directly. The rows of $G(T)$ are represented by losing sets as follows.

\begin{lemma}\label{lem:twins}
Let $T=(A,{\succ})$ be an $S$-positive tournament and $a\in A$. Then exactly one of $D(a)$ and $D(a)\cup\{a\}$ loses.
\end{lemma}
\begin{proof}
Let $B=D(a)$. Replace $a$ in $T$ by a component $\{a,a'\}$ with $a\succ a'$, where $a'\in U\setminus A$, and denote the resulting tournament by $\hat T$. Since $T$ is $S$-positive, \Cref{lem:cloning} implies that $S(\hat T)$ contains every alternative of $A\setminus\{a\}$ and at least one of $a$ and $a'$. Since both $A$ and $S(\hat T)$ are odd by \Cref{lem:switching}, exactly one of $a$ and $a'$ is chosen.

The dominion of $a'$ in $A$ is $B$, so $a'$ is chosen if and only if $B$ wins. Similarly, the restriction of $\hat T$ to $(A\setminus\{a\})\cup\{a'\}$ is a copy of $T$ with $a'$ in place of $a$. In this copy, the dominion of $a$ corresponds to $B\cup\{a\}$, so $a$ is chosen if and only if $B\cup\{a\}$ wins. Thus, exactly one of $B$ and $B\cup\{a\}$ loses.
\end{proof}

We represent a set $B\subseteq A$ by its \emph{sign vector}, whose entry is $1$ at alternatives in $B$ and $-1$ at all other alternatives. The sign vector of the losing set in \Cref{lem:twins} agrees with the row of $a$ in $G(T)$ except at the diagonal entry. By self-duality, the complement of the winning set also loses, and its sign vector agrees with the negated row of $a$ except at the diagonal entry.

The remaining argument works as follows. If $S(T)\ne\bp(T)$ for some tournament $T$, the minimax theorem yields an integer combination of rows of $G(T)$ that is positive in every coordinate. Representing each row by losing sets turns this combination into a list in which every alternative belongs to a strict majority of the sets, which contradicts \Cref{lem:losing-list}.

\begin{lemma}\label{lem:certificate}
Let $T=(A,{\succ})$ be a tournament and $X\subseteq A$ an odd set. For $a\in A$, let $g_a=(g_{ac})_{c\in X}$ denote the row of $a$ in $G(T)$, restricted to the columns in $X$. If $X\ne\bp(T)$, there are integers $h_a$ for $a\in A$ such that
\[
 \sum_{a\in A} h_a g_a\ge\mathbf1
 \qquad\text{and}\qquad h_x\ge0\quad\text{for all }x\in A\setminus X.
\]
\end{lemma}
\begin{proof}
Consider the zero-sum game with columns indexed by $X$ and rows
\[
 \{\pm g_a\colon a\in X\}\cup\{g_x\colon x\in A\setminus X\}.
\]
Suppose that some $p\in\Delta(X)$ gives every row a nonpositive payoff. Then $g_ap=0$ for every $a\in X$, and extending $p$ by zero yields an optimal strategy of the tournament game on $A$. Moreover, $p$ has full support on $X$. Otherwise, $p(a)=0$ for some $a\in X$, and the restriction of $p$ to $X\setminus\{a\}$ is a nonzero kernel vector of $G(T|_{X\setminus\{a\}})$, which has even order. This contradicts the invertibility of even-order principal submatrices. Hence, $X=\bp(T)$, a contradiction.

By the minimax theorem, some convex combination of the rows is positive in every coordinate. Hence, the polyhedron of nonnegative coefficients for which the combination of the rows dominates $\mathbf1$ is nonempty. Since it is defined by integer data, it contains a rational point, and multiplying by a common denominator yields integer coefficients. The lemma follows by absorbing the signs of the rows into the coefficients and setting the remaining coefficients to zero.
\end{proof}

\begin{figure}[tb]
	\centering
	\begin{tikzpicture}[>=Latex]
		\tikzstyle{vertex}=[minimum height={height("$d$")+6pt},inner sep=0,circle,draw]
		\tikzstyle{component}=[circle,fill=gray!20,minimum size=1.8cm]
		\tikzstyle{dot}=[circle,fill,inner sep=0,minimum size=3.5pt]
		\tikzstyle{small}=[->,>={Latex[length=3pt,width=2.5pt]},shorten >=0.5pt,shorten <=0.5pt]
		\foreach \v/\ang/\lab/\anc/\opp in {a/90/B_a/south/north, b/330/B_b/south west/north east, c/210/B_c/south east/north west}{
			\node[component] (B\v) at (\ang:2) {};
			\begin{scope}[shift={(\ang:2)}]
				\foreach \i in {0,...,4}{\node[dot] (\v\i) at (90+72*\i:0.55) {};}
				\foreach \i in {0,...,4}{
					\pgfmathtruncatemacro{\j}{mod(\i+1,5)}
					\pgfmathtruncatemacro{\k}{mod(\i+2,5)}
					\draw[small] (\v\i)--(\v\j);
					\draw[small] (\v\i)--(\v\k);
				}
			\end{scope}
			\node[anchor=\anc,inner sep=2pt] at (B\v.\opp) {$\lab$};
		}
		\node[vertex] (x) at (0,-2.7) {$x$};
		\draw[->] (x)--(Ba);
		\draw[->] (Bb) to[bend left=20] (x);
		\draw[->] (Bc) to[bend right=20] (x);
		\draw[->] (Ba)--(Bb);
		\draw[->,preaction={draw=white,line width=4pt,-,shorten <=4pt,shorten >=4pt}] (Bb)--(Bc);
		\draw[->] (Bc)--(Ba);
	\end{tikzpicture}
	\caption{Replacing each alternative of a 3-cycle on $X=\{a,b,c\}$ by a copy of $C_5$ and adding an alternative $x\in A\setminus X$ with $D(x)\cap X=\{a\}$. Components are shaded, and an arrow from or to a component refers to all of its alternatives. The dominion of $x$ is the union of the components $B_a$ with $a\in D(x)\cap X$.}
	\label{fig:blowup}
\end{figure}
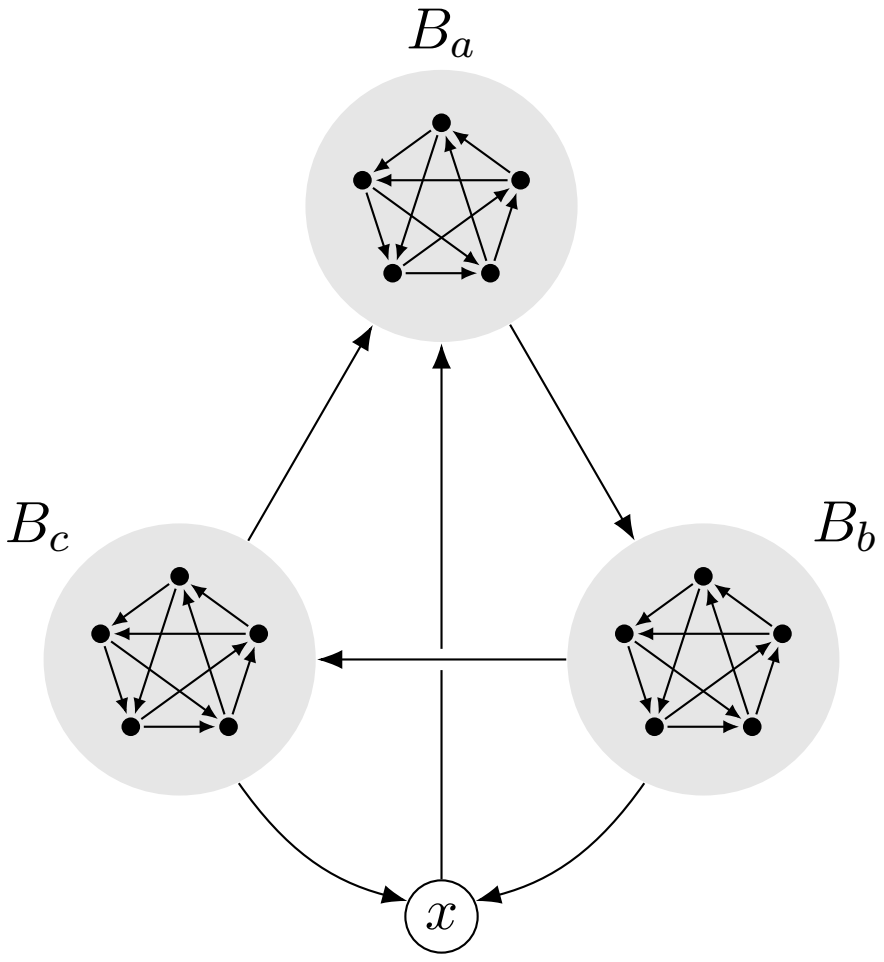

\begin{proof}[Proof of \Cref{thm:core}]
Let $T=(A,{\succ})$ be a tournament and $X=S(T)$. By \alphahat and \Cref{lem:switching}, $T|_X$ is $S$-positive and $X$ is odd. Suppose that $X\ne\bp(T)$, and let $h_a$ be as in \Cref{lem:certificate}. We represent each term $h_ag_a$ by $4|h_a|$ losing sets; the factor four compensates for the errors at the diagonal entries and keeps the orders of the components odd.

Let $\hat T$ be the tournament obtained from $T|_X$ by replacing every $a\in X$ with a component $B_a$ that induces a copy of the cyclic tournament $C_{4|h_a|+1}$, in which each alternative dominates the next $2|h_a|$ alternatives in cyclic order (see \Cref{fig:blowup}). By \Cref{lem:cloning}, $S(\hat T)$ intersects every component. Since every component is vertex-transitive, it is contained in $S(\hat T)$ by the observation at the end of \Cref{sec:cloning}. Hence, $\hat T$ is $S$-positive.

For every $x\in A\setminus X$, replacing the alternatives of $X$ in $T|_{X\cup\{x\}}$ by their components yields a tournament in which the dominion $D_x$ of $x$ is the union of the components $B_a$ with $a\in D(x)\cap X$. Since $S(X\cup\{x\})=X$ by \alphahat, \Cref{lem:cloning} shows that $x$ is not chosen from this tournament. Hence, $D_x$ loses on $\hat T$. Its sign vector has entry $g_{xc}$ at every alternative of $B_c$.

For every $a\in X$ with $h_a\ne0$, remove one alternative from $B_a$ and apply \Cref{lem:twins} in $\hat T$ to each of the remaining $4|h_a|$ alternatives $y\in B_a$. If $h_a>0$, take the losing set among $D_{\hat T}(y)$ and $D_{\hat T}(y)\cup\{y\}$, and if $h_a<0$, take the complement of the winning set. For $c\in X\setminus\{a\}$, each of these sets has entry $g_{ac}$ at every alternative of $B_c$ if $h_a>0$ and entry $-g_{ac}$ if $h_a<0$. Moreover, their sign vectors sum to at least $-2$ at every alternative of $B_a$. Indeed, the rows of $G(\hat T)$ for the alternatives of $B_a$ sum to zero at every alternative of $B_a$ since $B_a$ induces a regular tournament. Removing one row changes this sum by at most one, and replacing the zero diagonal entry by $\pm1$ changes it by at most one more.

Now consider the list consisting of these sets and of $4h_x$ copies of $D_x$ for every $x\in A\setminus X$. Its length $m=4\sum_{a\in A}|h_a|$ is positive since $\sum_{a\in A}h_ag_a\ge\mathbf1$. Since $g_{cc}=0$, the sign vectors of the list sum to at least
\[
 4\sum_{a\in A}h_ag_{ac}-2\ge 2
\]
at every alternative of $B_c$ for every $c\in X$. Hence, every alternative of $\hat T$ belongs to a strict majority of the sets, contradicting \Cref{lem:losing-list}. Thus, $S(T)=\bp(T)$.
\end{proof}

We conclude this section with the proof of the bound in \Cref{rem:finite}, which follows by bounding the orders of the tournaments used in the proof of \Cref{thm:core}.

\begin{proof}[Proof of \Cref{rem:finite}]
Let $T$ be a tournament of order $n$ as in the proof of \Cref{thm:core}. The coefficients in \Cref{lem:certificate} can be chosen with $|h_a|\le n^{n/2}$. Indeed, take nonnegative coefficients of the rows in its proof whose combination dominates $\mathbf1$, and subtract nonnegative multiples of unit vectors to obtain equality with $\mathbf1$. In a representation of $\mathbf1$ with the fewest terms, the vectors are linearly independent, since otherwise we could vary the coefficients along a dependence until one of them vanishes. If there are $k$ terms, we restrict the equality to $k$ coordinates that give a nonsingular square system. By Cramer's rule, multiplying the coefficients by the absolute value of the determinant gives positive integers. Each of them is at most $k^{k/2}\le n^{n/2}$ by Hadamard's inequality, since all entries of the system and its right-hand side have absolute value at most one. Since the absolute value of the determinant is at least one, dropping the subtracted terms preserves the inequality. Hence, $m\le M=4n^{1+n/2}$, and $\hat T$ has order at most $n+m$. The proof of \Cref{lem:losing-list} compares $\hat T$ with $P_d$ of order $r\le 3m^2$, so it uses at most $n+m+r$ alternatives. This also covers the applications of \Cref{lem:cloning,lem:twins}. The proofs of \Cref{lem:cardinality,lem:majority} compare $P_d$ with a copy of $P_d$ or with $C_3$ and thus use at most $2r$ alternatives, and the proof of \Cref{lem:singletons} uses five. Since $n\le M$ and $r\le 3M^2$, all these orders are at most
\[
 6M^2=96n^{n+2}.
\]
\end{proof}

\section{Proof of \texorpdfstring{\Cref{thm:main}}{Theorem 1}}\label{sec:proof-main}

We derive \Cref{thm:main} from \Cref{thm:core} using the following lemma, which is due to \citet{BBSS14a}. We include its short proof for completeness.

\begin{lemma}[\citealp{BBSS14a}]\label{lem:lower}
Every stable tournament solution $S$ satisfies $\mu_n(S)\ge n/2$ for every $n\ge2$, with equality if and only if $S$ satisfies \lrs on all tournaments of order~$n$.
\end{lemma}
\begin{proof}
Let $T=(A,{\succ})$ be a tournament of order $n$ and suppose that some $a\in A$ is chosen neither from $T$ nor from $T^a$. Let $X=S(A\setminus\{a\})$. By \alphahat, $S(T)=S(T^a)=X$, and $a$ is not chosen from $X\cup\{a\}$ in either $T$ or $T^a$. Let $B=D(a)\cap X$; in $T^a$, the dominion of $a$ in $X$ is $X\setminus B$. Let $\hat T$ be a tournament on two disjoint copies $X'$ and $X''$ of $X$, where $b'$ and $b''$ denote the copies of $b\in X$, such that $\hat T|_{X'}$ and $\hat T|_{X''}$ are copies of $T|_X$ and $b'$ dominates $c''$ if and only if $b$ and $c$ both lie in $B$ or both lie in $X\setminus B$. Identifying both copies with $X$, every alternative of either copy has dominion $B$ or $X\setminus B$ in the other copy, so, just like $a$, it is not chosen when added to the other copy. Hence, both $X'$ and $X''$ are $S$-stable in $\hat T$, a contradiction.

Thus, for every alternative $a$, the labeled tournaments of order $n$ fall into pairs $\{T,T^a\}$, and $a$ is chosen from at least one tournament of each pair. Hence, $a$ is chosen from at least half of these tournaments, with equality for every $a$ if and only if \lrs holds at order $n$. Summing over all alternatives gives the claim.
\end{proof}

Together with \Cref{thm:core}, \Cref{lem:lower} yields our main result.

\begin{proof}[Proof of \Cref{thm:main}]
By \Cref{lem:lower}, \bp attains the lower bound $n/2$ at every order. Hence, a stable tournament solution $S$ is most discriminating if and only if $\mu_n(S)=n/2$ for all $n\ge2$, which by \Cref{lem:lower} holds if and only if $S$ satisfies \lrs. By \Cref{thm:core}, \bp is the only such tournament solution.
\end{proof}

We conclude with the proof of the equivalence in \Cref{rem:even}.

\begin{proof}[Proof of \Cref{rem:even}]
The direction from left to right follows from \Cref{lem:switching}. For the converse, let $S$ be a stable tournament solution that never chooses all alternatives from a tournament of even order. Then every choice set is odd, since $S(S(T))=S(T)$ by \alphahat. Suppose that \lrs fails, and choose a tournament $T=(A,{\succ})$ and an alternative $a\in A$ violating \lrs such that $n=|A|$ is minimal. Then \Cref{lem:switching} applies to all tournaments of order less than $n$. By the proof of \Cref{lem:lower}, $a$ is chosen from both $T$ and $T^a$. Let $X=S(A\setminus\{a\})$. If $a$ were not chosen from $X\cup\{a\}$, then \gammahat, applied to $A\setminus\{a\}$ and $X\cup\{a\}$, would give $S(T)=X$. Hence, $a$ is chosen from $X\cup\{a\}$ in both $T$ and $T^a$, and minimality yields $X=A\setminus\{a\}$. Since $X$ is odd, $n$ is even. Now every odd $W\subseteq A$ is chosen by at most one switch of $T$: if $T^Y$ chooses $W$, then $W\ne A$, and \alphahat and \Cref{lem:switching} determine $Y\cap W$ up to complementation. Moreover, no $b\in A\setminus W$ may be chosen from $W\cup\{b\}$, and by the proof of \Cref{lem:lower}, this holds for at most one of the two options for $b$. Since all $2^{n-1}$ switches of $T$ choose odd sets and $A$ has $2^{n-1}$ odd subsets, every odd subset of $A$ is chosen by some switch. However, by \alphahat and \Cref{lem:switching} applied to $T|_{A\setminus\{a\}}$, a switch choosing $A\setminus\{a\}$ is $T$ or $T^a$, and both choose $a$, a contradiction.
\end{proof}

\section*{Acknowledgments}

This material is based on work supported by the Deutsche Forschungsgemeinschaft under grant BR~2312/14-1. The results of this paper were found with the help of ChatGPT Astra 6.3, Claude Fable 5.2, and Claude Opus 5.5 under the author's guidance. The original write-up was produced by Opus 5.5 and then edited by the author.


\begin{thebibliography}{15}
\providecommand{\natexlab}[1]{#1}
\providecommand{\url}[1]{\texttt{#1}}
\expandafter\ifx\csname urlstyle\endcsname\relax
  \providecommand{\doi}[1]{doi: #1}\else
  \providecommand{\doi}{doi: \begingroup \urlstyle{rm}\Url}\fi

\bibitem[Arrow(1951)]{Arro51a}
K.~J. Arrow.
\newblock \emph{Social Choice and Individual Values}.
\newblock New Haven: Cowles Foundation, 1st edition, 1951.
\newblock 2nd edition 1963.

\bibitem[Arrow(1959)]{Arro59a}
K.~J. Arrow.
\newblock Rational choice functions and orderings.
\newblock \emph{Economica}, 26:\penalty0 121--127, 1959.

\bibitem[Brandl and Brandt(2026)]{BrBr26b}
F.~Brandl and F.~Brandt.
\newblock Equilibrium play without mutual knowledge of rationality.
\newblock 2026.
\newblock Working paper.

\bibitem[Brandl et~al.(2016)Brandl, Brandt, and Seedig]{Bran13a}
F.~Brandl, F.~Brandt, and H.~G. Seedig.
\newblock Consistent probabilistic social choice.
\newblock \emph{Econometrica}, 84\penalty0 (5):\penalty0 1839--1880, 2016.

\bibitem[Brandt(2011)]{Bran11b}
F.~Brandt.
\newblock Minimal stable sets in tournaments.
\newblock \emph{Journal of Economic Theory}, 146\penalty0 (4):\penalty0
  1481--1499, 2011.

\bibitem[Brandt and Harrenstein(2011)]{BrHa11a}
F.~Brandt and P.~Harrenstein.
\newblock Set-rationalizable choice and self-stability.
\newblock \emph{Journal of Economic Theory}, 146\penalty0 (4):\penalty0
  1721--1731, 2011.

\bibitem[Brandt et~al.(2016)Brandt, Brill, and Harrenstein]{BBH15a}
F.~Brandt, M.~Brill, and P.~Harrenstein.
\newblock Tournament solutions.
\newblock In F.~Brandt, V.~Conitzer, U.~Endriss, J.~Lang, and A.~D. Procaccia,
  editors, \emph{Handbook of Computational Social Choice}, chapter~3. Cambridge
  University Press, 2016.

\bibitem[Brandt et~al.(2018)Brandt, Brill, Seedig, and Suksompong]{BBSS14a}
F.~Brandt, M.~Brill, H.~G. Seedig, and W.~Suksompong.
\newblock On the structure of stable tournament solutions.
\newblock \emph{Economic Theory}, 65\penalty0 (2):\penalty0 483--507, 2018.

\bibitem[Fisher and Ryan(1995)]{FiRy95a}
D.~C. Fisher and J.~Ryan.
\newblock Tournament games and positive tournaments.
\newblock \emph{Journal of Graph Theory}, 19\penalty0 (2):\penalty0 217--236,
  1995.

\bibitem[Kiefer(2024)]{Kief24a}
L.~D. Kiefer.
\newblock Local reversal symmetry and the bipartisan set.
\newblock Master's thesis, Technical University of Munich, 2024.

\bibitem[Laffond et~al.(1993)Laffond, Laslier, and {Le Breton}]{LLL93b}
G.~Laffond, J.-F. Laslier, and M.~{Le Breton}.
\newblock The bipartisan set of a tournament game.
\newblock \emph{Games and Economic Behavior}, 5\penalty0 (1):\penalty0
  182--201, 1993.

\bibitem[Laffond et~al.(1996)Laffond, Lain{\'e}, and Laslier]{LLL96a}
G.~Laffond, J.~Lain{\'e}, and J.-F. Laslier.
\newblock Composition-consistent tournament solutions and social choice
  functions.
\newblock \emph{Social Choice and Welfare}, 13\penalty0 (1):\penalty0 75--93,
  1996.

\bibitem[Laslier(1997)]{Lasl97a}
J.-F. Laslier.
\newblock \emph{Tournament Solutions and Majority Voting}.
\newblock Springer-Verlag, 1997.

\bibitem[McGarvey(1953)]{McGa53a}
D.~C. McGarvey.
\newblock A theorem on the construction of voting paradoxes.
\newblock \emph{Econometrica}, 21\penalty0 (4):\penalty0 608--610, 1953.

\bibitem[Tideman(1987)]{Tide87a}
T.~N. Tideman.
\newblock Independence of clones as a criterion for voting rules.
\newblock \emph{Social Choice and Welfare}, 4\penalty0 (3):\penalty0 185--206,
  1987.

\end{thebibliography}
\end{document}